\PassOptionsToPackage{dvipsnames,table}{xcolor}
\documentclass[%
 reprint,
 superscriptaddress,
nofootinbib,
 amsmath,amssymb,
 aps,
superscriptaddress
]{revtex4-2}

\usepackage{graphicx}
\usepackage{dcolumn}
\usepackage{bm}
\usepackage{hyperref}
\usepackage[mathlines]{lineno}
\usepackage{diagbox}
\usepackage{tabularx}
\usepackage[dvipsnames]{xcolor}
\usepackage{adjustbox}
\usepackage{booktabs, tabularx, array}
\usepackage[table]{xcolor}
\usepackage{float}
\usepackage{longtable}
\usepackage{colortbl}
\usepackage{enumitem}   

\definecolor{Gray}{gray}{0.9}

\newcommand{\Et}{E_T}
\newcommand{\Em}{E_M}
\newcommand{\arm}[2]{#1^{\mathrm{#2}}}

\newcolumntype{Y}{>{\centering\arraybackslash}X}
\newcolumntype{Z}{>{\raggedright\arraybackslash}X}

\newcolumntype{P}[1]{>{\raggedright\arraybackslash}p{#1}}

\newcommand{\PreserveBackslash}[1]{\let\temp=\\#1\let\\=\temp}
\newcolumntype{C}[1]{>{\PreserveBackslash\centering}p{#1}}

\begin{document}

\preprint{APS/123-QED}

\title{Pendulums versus muons: Context alone does not drive students' perceptions of lab authenticity}



\author{Mike Verostek}
\affiliation{Laboratory of Atomic and Solid State Physics, Cornell University, Ithaca, New York 14853, USA}
\affiliation{Laboratory of Elementary Particle Physics, Cornell University, Ithaca, New York 14853, USA}

\author{Cristina Schlesier}
\affiliation{Department of Physics, Cornell University, Ithaca, New York 14853, USA}

\author{Peter Wittich}
\affiliation{Laboratory of Elementary Particle Physics, Cornell University, Ithaca, New York 14853, USA}

\author{N.G. Holmes}
\email{ngholmes@cornell.edu}
\affiliation{Laboratory of Atomic and Solid State Physics, Cornell University, Ithaca, New York 14853, USA}



\date{\today}

\begin{abstract}

Introductory physics lab curricula are often designed to engage students with skills and practices authentic to experimental physics research. However, little research has gone toward understanding which curricular design components contribute to specific student outcomes. Research on Course-based Undergraduate Research Experiences (CUREs) has suggested that engaging students in work that has ``broad relevance'' to the scientific community may be one lab design element that can support improved student outcomes. In this study, we aim to isolate the effect of broad relevance on the extent to which students see their lab experience as authentic by running two experimentation-based labs in parallel: one that increases broad relevance through the use of muon detectors, and one that uses equipment typical to an introductory physics lab and not relevant beyond the classroom. We measure student perceptions of authenticity by coding $N=1,420$ end-of-semester reflections with a human-in-the-loop large language model pipeline. We find a statistically significant but small increase (9.0 percentage points, 95\% CI [3.6, 14.3]) in the share of reflections expressing authentic experiences in the muon detection lab (46.8\% vs. 37.8\%), primarily driven by a larger share of students indicating that the lab helped them understand real research. We conclude by interpreting these results alongside a prior study of these labs that found no differences across a range of student outcomes, and alongside results from a physics CURE that used similar methods to measure authenticity.

\end{abstract}

\maketitle

\section{\label{sec:Intro}Introduction}
Integrating experiences into the undergraduate physics curriculum that represent what physics looks like in the ``real world'' is commonly promoted as a high priority for physics educators \cite{noauthor_engage_2012_v2, quinn_framework_2012, subcommittee_of_the_aapt_committee_on_laboratories_aapt_2014, heron_phys21_2016, laursen_levers_2019, singer_americas_2005, holmes_introductory_2018, smith_best_2021}. Instructional labs in particular have become a place where much effort in physics education research has gone toward designing non-traditional\footnote{Introductory lab curricula are commonly dichotomized into ``traditional'' labs, characterized by rigid procedures and verification of physical concepts for content reinforcement, and ``non-traditional'' labs that eschew this rigidity to focus on development of experimental skills. Referring to non-traditional lab formats collectively as ``experimentation-based'' labs is one way to articulate this dichotomy.} ``experimentation-based'' labs to better immerse students in the skills, practices, and ways of thinking aligned with experimental physics \cite[\textit{e.g.},][]{may_historical_2023, etkina_role_2002, beichner_introduction_2000_v2, dounas-frazer_modelling_2018, zwickl_incorporating_2014, smith_direct_2020}. By having students take part in activities that simulate many aspects of experimental physics research, these labs work toward the goal of providing an ``authentic'' experience \cite{holmes_introductory_2018, etkina_design_2010}. 

In recent years, course-based undergraduate research experiences (CUREs) have taken this pursuit of authenticity a step further, enabling students to conduct novel research in the context of a normal class rather than merely simulating it \cite{auchincloss_assessment_2014, rodenbusch_early_2016, bangera_course-based_2014}. To achieve this, CUREs operate based on five key components: 1) use of scientific practices, 2) discovery, 3) broad relevance, 4) collaboration, 5) iteration \cite{auchincloss_assessment_2014}. The second and third of these requirements most strongly distinguish CUREs from other experimentation-focused labs: in a CURE, students' work should result in \textit{novel discovery} and have \textit{broad relevance}, meaning that their results are of interest to the wider scientific community \cite{auchincloss_assessment_2014}. 

The collection of experimentation-based lab curricula and CURE implementations illustrate many ways that activities akin to those carried out by professional scientists can be embedded into instructional labs, often in the name of providing students with a more authentic experience \cite{miller_addressing_2018, auchincloss_assessment_2014}. Yet little research has gone toward understanding which lab design elements specifically impact student perceptions of authenticity. In the context of CUREs, for instance, literature reviews indicate that little research to date has attempted to isolate the effects of the five CURE components on student outcomes \cite{buchanan_current_2022, corwin_modeling_2015}. Meanwhile, many studies have shown that experimentation-based labs emphasizing scientific practices, iteration, collaboration, and agency have positive a impact on students' experimental skills and attitudes \cite[e.g.,][]{etkina_how_2008, walsh_assessment_2018, zwickl_model-based_2015, sulaiman2023students, wilcox_developing_2017}, but few (none that we could find) have studied whether students view their lab experience as authentic. It also remains unclear whether building CURE elements like broad relevance into experimentation-based labs would lead students to perceive them as more authentic, even if they are not conducting ``real'' research.

This study begins to address these gaps by carrying out a quasi-experimental study contrasting two flavors of labs that systematically vary along the axis of broad relevance. The first is what we will refer to as the SALT lab, where concepts and apparatus are at the level typical of introductory physics and are not relevant beyond the classroom. The second lab is what we will refer to as the PEPPER lab, where the concepts and apparatus are applicable to experimental particle physics research, though results are not directly relevant to particle physics researchers.\footnote{The PEPPER label was initially an acronym that combined ``Experimental Particle Physics'' and ``Physics Education Research.'' The SALT label was assigned as a convenient contrast that represented ``Simulated Authenticity''. These labels are not meaningful acronyms and should be considered as experimental conditions, rather than ``named teaching methods''~\cite{sundstrom_relative_2026, strubbe_beyond_2020}.} In designing these labs, we drew on the CURE framework established by \citeauthor{auchincloss_assessment_2014} for our definition of broad relevance: engaging students in work that has application and relevance to physics research outside the classroom \cite{auchincloss_assessment_2014}. We do not assume students find muons or the underlying physics \textit{personally} meaningful, but the tasks and equipment in PEPPER are unambiguously more relevant to contemporary physics research than those in SALT. Both courses engage students in many scientific practices, iteration, failure, and collaboration.

In a previous study, we measured gains in student performance on a variety of lab metrics and found no difference between SALT and PEPPER, indicating the more relevant activities did not have an impact \cite{markert2026cure}. Here, we examine broad relevance from a different angle: whether students see their experience as authentic. Specifically, we seek to answer the following research questions:

\begin{enumerate}
    \item How does varying the broad relevance of lab content relate to the frequency with which students discuss authentic experiences? 
    \item When students discuss authentic lab experiences, which components of the research process are most often mentioned together with them?
\end{enumerate}

Using a previously developed codebook \cite{oliver_student_2023} to analyze student writing, we find a statistically significant but small increase in instances of students reporting that they understand what real research is in PEPPER. We conclude by discussing the ways student depictions of authenticity differed between CUREs and other experimentation-focused labs.

\section{\label{sec:Background}Background}
\subsection{Conceptualizing authenticity}
The term ``authentic'' is used in many different ways across science education, making it difficult to define and measure concisely \cite{rowland_we_2016, hutchison2008epistemological, schriebl2023modelling}. Despite this variation, the ways authors use the term ``authentic'' generally revolve around two conceptualizations, described by \citeauthor{hutchison2008epistemological} \cite{hutchison2008epistemological} as ``disciplinary authenticity'' and ``personal authenticity.'' Disciplinary authenticity refers to the similarity between the activity of students and the activity of professional scientists, while personal authenticity refers to a student's sense that the activity is relevant to them. Similarly, a literature review by \citeauthor{rowland_we_2016} \cite{rowland_we_2016} found the top two definitions of authenticity to be ``Experience of what scientists `do' (practices)'' and ``Ownership/personal relevance to student.'' Here, we adopt \citeauthor{hutchison2008epistemological}'s vocabulary of ``disciplinary'' and ``personal'' authenticity, and summarize key arguments for both conceptualizations. For a more thorough treatment, see \cite{hutchison2008epistemological}.

The distinction between disciplinary authenticity and personal authenticity lies in where the authenticity is presumed to reside. Disciplinary authenticity studies conceptualize authenticity as a property of the curriculum itself (\cite[\textit{e.g.},][]{chinn_epistemologically_2002_v2, weaver_inquiry-based_2008, songer2003research, peffer_science_2015, toth2002mapping}. In this view, a curriculum is authentic if it has students engage in practices authentic to the discipline \cite{hutchison2008epistemological}. Studies situating authenticity in this way might measure authenticity by counting the occurrences of students performing certain authentic activities (e.g., \cite{chinn_epistemologically_2002_v2}), or assessing sophistication of student responses to a task against an expert-like reference (e.g., \cite{cuevas2005improving}).


Meanwhile, studies that forefront personal authenticity tend to prioritize whether and how an activity is meaningful to individuals in a given situation (\cite[\textit{e.g.},][]{barton1998teaching, buxton2006creating, rivera_maulucci_urban_2014, crawford2012moving, rahm_value_2003}. One variant of personal authenticity identifies authentic activities as those a student perceives as useful in real-life settings \cite{barab2000co, barab_doing_2001}. In this view, authenticity resides within the student rather than the curriculum itself. It is linked to how students understand the meanings and purposes of the activities in which they are engaging. This perspective stems from literature on situated learning and legitimate peripheral participation, which emphasize the importance of the context in which learning takes place \cite{brown_situated_1989, lave_situated_1991}. In their seminal paper on situated cognition, \citeauthor{brown_situated_1989} describe conceptual knowledge as a set of ``tools'' whose meanings are \textit{situated}, in that their meanings are always at least partially inherited from the context of their use \cite{brown_situated_1989}. They assert that ``When authentic activities are transferred to the classroom, their context is inevitably transmuted; they become classroom tasks and part of the school culture.'' Once ``real'' scientific practices --- authentic in the disciplinary conceptualization --- are placed into a classroom setting, students may only view them as meaningful for \textit{school} purposes rather than for their actual use in a non-school context. In this way, students may perform activities associated with ``authentic research,'' but may not learn how to appropriate their knowledge going forward in real-life settings. 

This interpretation illustrates a primary critique of the disciplinary view of authenticity: attributing authenticity to a curriculum assumes that its practices are meaningful to students in the way the curriculum is designed to elicit. Students import the meanings and norms inherent to the ``culture of school'' the moment they step foot into a classroom \cite{brown_situated_1989}. As \citeauthor{hutchison2008epistemological} notes, ``An activity that is authentic to science when done by a scientist can have a different meaning, a different authenticity, to a student engaging in it in school'' \cite{hutchison2008epistemological}. If students, for example, value their lab work primarily in terms earning a high grade or achieving the ``correct'' answer, their thinking differs from that of professional researchers --- even if the students outwardly appear to be doing the same activities. Measuring this type of authentic engagement, however, can be difficult because it requires more in-depth study of student thinking.

Researchers \citeauthor{hay2001constructivism} offer an example of how different environments shape the meaning students make of their activities \cite{hay2001constructivism}. This study compares two summer camps for middle-school students: one in which students carried out simulated research and had wide latitude to design their own projects, and another in which they participated in simpler support tasks for scientists conducting real research. The learning outcomes between the groups differed in many ways. Students in the simulated research camp had to invent their own procedures and practices, and the authors described their learning as having a ``creative and critical'' character \cite{hay2001constructivism}. Students in the research participation camp, who had little say in the direction of the project, focused on replicating expert-like processes centered around data collection and analysis that the scientists directed them to perform. 

Performing these ``real'' practices fostered a deeper understanding that they were valued by experts and supported their belonging in the scientists' community. Critically however, their ability to apply these scientific practices to a new scenario did not significantly improve following the camp \cite{hay2001constructivism}. The authors posit that since students did not learn from the construction of new ideas, but rather ``blind faith'' in the expertise of the scientists, they were not able to use it in a new context. Clearly this does not mean students engaging in real research in a class setting cannot learn these skills, but it should not be assumed that they come along for the ride.   

The authors argue that both groups of students engaged in authentic activities, but those authentic activities were instantiated differently and resulted in different outcomes. When instructors design courses for authenticity, disparate ideas of what constitutes ``authentic'' may therefore cause instructors to misalign curricular activities with desired learning outcomes. As researchers, it is therefore critical to be explicit about which aspects of authenticity are being measured, how, and what follows for curricular design. For example, a survey asking whether students were expected to do novel research may not reveal what those tasks mean to students in practice \cite{linn_undergraduate_2015, ballen_discovery_2018}, and as \citeauthor{hay2001constructivism} suggest, a strong sense of doing real science can coexist with limited ability to use what was learned in practice. 


Undergraduate laboratory courses are a natural setting for examining how disciplinary and personal authenticity relate. Experimentation-based labs offer students open-ended questions and ownership, though the results are not new to the field; CUREs engage students in novel research with broader relevance, but commonly do so through smaller and well-defined contributions to a larger research goal. In the following section we summarize some prior results of studies on student perceptions of authenticity in lab contexts, particularly in the context of CUREs where broad relevance is an explicit component of their design, in order to position our current study in the literature. We also describe the instrument we used to measure authenticity, a ``Memo to Future Researchers,'' and the associated study on a large-scale physics CURE that created it \cite{oliver_student_2023}.

\subsection{Prior studies on broad relevance and authenticity}

Although there is a broad literature on authenticity in science education, most discussion of authenticity in undergraduate STEM labs has been in the context of CUREs \cite{goodwin_is_2021, rowland_we_2016, von2023building, munn_how_2017}. For example, \citeauthor{goodwin_is_2021} \cite{goodwin_is_2021} and \citeauthor{von2023building} \cite{von2023building} used the Laboratory Course Assessment Survey (LCAS) \cite{corwin_laboratory_2015} to measure which CURE components students perceived to be present in the lab (broad relevance, collaboration, etc.), and added supplemental questions asking whether students perceived that they did real research. Both studies concluded that CURE students found their experience authentic, based on the number who reported doing real research and engaging in relevant discovery. \citeauthor{goodwin_is_2021} also compared CURE students' perceptions of authenticity with those of students in an experimentation-based lab, finding that the Relevant Discovery element was ``particularly powerful in enhancing student perceptions of research authenticity in a CURE'' \cite{goodwin_is_2021}.

\citeauthor{rowland_we_2016} similarly compared reflections from a CURE with those from an experimentation-based laboratory \cite{rowland_we_2016}, but come to different conclusions. The authors' conclusions echo the point made in the \citeauthor{hay2001constructivism} study discussed in the previous section: both groups of students participated in authentic activities, but in different ways that led to different learning outcomes. Students in both groups reported gaining insight into what research is like. CURE students, however, more often described themselves as conducting or contributing to real research, whereas experimentation-based lab students more often described the labs as resembling real laboratory work and giving them a sense of how research is done \cite{rowland_we_2016}. This interpretation frames the impact of broad relevance as shifting the \textit{kind} of authenticity experienced by students.

\begin{figure}
    \centering
    \includegraphics[]{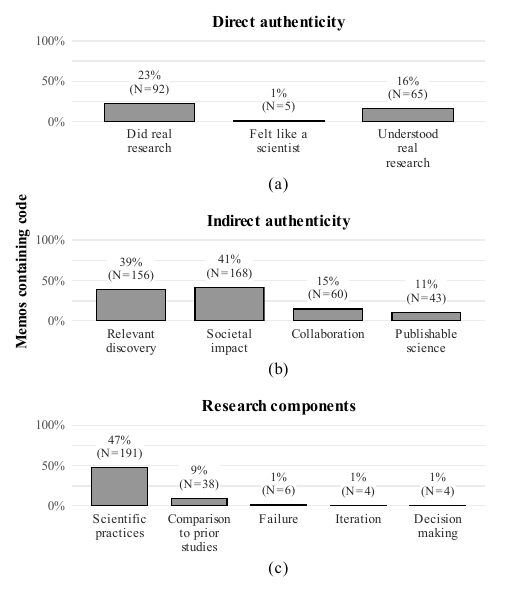}
    \caption{Frequency of code application on the ``Memo to Future Researchers'' assignment reported in \citeauthor{oliver_student_2023} \cite{oliver_student_2023}, which studied student experiences with authenticity in a large introductory physics CURE. Research component codes were only coded when in proximity to a direct or indirect authenticity code.}
    \label{fig:boulder_codes}
\end{figure}

One study on student perceptions of authenticity in physics was conducted in the context of the Colorado PHysics Laboratory Academic Research Effort (C-PHLARE), the first large-scale physics CURE \cite{werth_impacts_2022, oliver_student_2023}. C-PHLARE was conducted remotely during the COVID-19 pandemic and relied on analysis of a large open source data set to engage students in publishable research (the researchers and students collaboratively published a paper summarizing the results of the students' analysis during the course~\cite{mason2023coronal}). The study examined the extent to which students felt they participated in authentic research using an open-ended end-of-semester assignment, a ``Memo to Future Researchers,'' that asked students to describe their experience for future students without explicitly asking about authenticity. 

Students' experiences were coded for \textit{direct authenticity} and \textit{indirect authenticity}. Direct authenticity captured instances where students ``explicitly talked about their research experience as authentic'' and comprised three subcodes: \textit{did real research}, \textit{felt like a scientist}, and \textit{understood real research}. Indirect authenticity captured instances where students described features of the experience that align with authentic research without explicitly labeling the experience as authentic: \textit{relevant discovery}, \textit{societal impact}, \textit{collaboration} with professional scientists, and \textit{publishable science}. These codes were pre-established by the researchers as ``authentic'' experiences, and were not identified as such by the student in the memo. Lastly, a set of \textit{Research components} codes encompassed the types of activities students did in the course and was used to understand which activities they associated with authentic experiences.

The authors concluded that ``most students did feel that they were participating in authentic research during this course'' \cite{oliver_student_2023}, indicated by the prevalence of direct and indirect authenticity codes. The code frequencies reported in \cite{oliver_student_2023} are reproduced in Fig. \ref{fig:boulder_codes}. Direct authenticity, in which students explicitly described their research as authentic, appeared in 23\% of memos for \textit{did real research}, 16\% for \textit{understood real research}, and 1\% for \textit{felt like a scientist}. A majority of the authenticity codes were indirect, predominantly consisting of \textit{relevant discovery} in 39\% of memos and \textit{societal impact} in 41\% of memos.

A follow-up study on authenticity in a physics CURE that centered around photovoltaics was also conducted \cite{merritt2026design}, and reported higher counts of authenticity in that version. The follow-up study, however, used a different end-of-semester assignment from C-PHLARE and studied a smaller cohort of students who were primarily physical science majors. It is therefore less relevant to the present study, which (as described below) uses the same memo assignment as \citeauthor{oliver_student_2023} and studies a more diverse population of introductory lab students \cite{oliver_student_2023}.

\subsection{Measuring authenticity in SALT and PEPPER}

In the current study, we examine how students in SALT and PEPPER --- introductory physics labs that were specifically \textit{not} designed as CUREs --- describe the authenticity of their experiences in the same ``Memo to Future Researchers’’ assignment as used in the C-PHLARE project \cite{oliver_student_2023}. Neither SALT nor PEPPER engages students in ``real'' research, meaning the \textit{indirect authenticity} components are intentionally absent from the course design. Students' results are generally not publishable or relevant to the scientific community, and they do not have societal impact. Students also do not collaborate with professional scientists, though they do collaborate with each other. We want to know how our students describe their experiences when the \textit{indirect authenticity} components that are forefronted in a CURE are absent: do students still describe the lab using the language of \textit{direct authenticity}?

Both SALT and PEPPER engage students in many scientific practices, iteration, failure, and collaboration. They also emphasize student agency, meaning students' ability to control their experiments from start to finish, which is more akin to the simulated research environments described in the literature \cite{hay2001constructivism, rowland_we_2016}. PEPPER, however, engages students in activities that are more relevant to contemporary physics research than those in SALT by centering its labs on experimental particle physics. Although students’ results are not relevant to practicing physicists as they would be in a CURE, their activities are embedded in a context of greater relevance to experimental physicists than typical introductory physics labs.

In a previous study, we measured gains in student performance on a variety of lab metrics and found no difference between SALT and PEPPER \cite{markert2026cure}. Alongside other recent studies \cite{ballen_discovery_2018, rowland_we_2016, hebert2021open, lansverk2020comparing, beck2023can}, this result called into question the role of broad relevance in instructional lab design. Here, we examine broad relevance from a different angle: whether students see their experience as authentic, as measured by the prevalence of direct authenticity codes their memos. Depending on an instructor’s learning goals, this may be a desired outcome, and it may be worth pursuing even if other outcomes are similar. 

We adopted the memo because it gives students flexibility to describe their experiences without direct prompting about authenticity. Because we do not ask students directly, we must to some degree infer what they considered authentic from their wording. However, the memo also offers a more unvarnished view of what students thought of their experience. It also allows more nuanced characterizations of an authentic experience: whereas other studies asked students the extent to which they did real research (\textit{e.g.}, \cite{goodwin_is_2021, von2023building}), the memo allows richer depictions, as evidenced by the \textit{understood real research} and \textit{felt like a scientist} codes that correspond more closely to elements of personal authenticity. Lastly, we chose the memo to future researchers because it allows us to discuss our results in the context of prior work on a full physics CURE \cite{oliver_student_2023}.

\section{\label{sec:Methods}Methods}
\subsection{Course Context}
Our study focuses on a large introductory experimental physics course primarily taken by physics and engineering students. Data were collected over a period of three semesters, referred to as semesters 1, 2, and 3. Both courses were the same across all three semesters, aside from small iterations on course design and grading (described below) and the lead instructor and assigned Teaching Assistants (TAs). Instruction was delivered entirely in person. The learning outcomes shared for both the SALT and PEPPER conditions of the course were as follows (see Ref.~\cite{holmes_operationalizing_2019}):

\begin{enumerate}
    \item[1.] Collect data and refine an experimental procedure iteratively and reflectively
    \item[2.] Evaluate the processes and outcomes of an experiment qualitatively and quantitatively
    \item[3.] Extend the scope of an investigation whether or not the results come out as expected
    \item[4.] Communicate the process and outcomes of an experiment
    \item[5.] Conduct an experiment collaboratively and ethically
\end{enumerate}

Each learning outcome included several sub-outcomes, ranging from comparing measurements to sharing responsibility for experimental tasks. Students attended one two-hour lab section (with 20-25 students per section) and one 50-minute lecture per week (with 200-300 students per lecture). All students attended one of two weekly lecture sections, with no divisions for SALT or PEPPER lab conditions. Students also completed approximately weekly homework tutorials or reflection exercises. 

The structure of group work was the same for both semesters and conditions. Students worked in groups of two to four for each experiment. Lab groups were self-selected in the first lab session and changed twice over the course of the semester. For the final lab module, lab section TAs could intervene in group arrangement. Each group also completed a ``partner agreement'' every time they were rearranged. In these agreements, members introduced themselves to the group, discussed collective and individual goals in the course, and planned out group organization such that each member could be involved in their desired lab tasks \cite{dew_group_2024}. 


Lab groups each submitted one set of lab notes by the end of the lab period, which were graded by the teaching assistants (TAs) using a GPA scale. The GPA scale was from zero to four (shared with students at the start of the semester). In semesters 2 and 3, a ``check-out'' system was used; in each session, students prepared their final claims and evidence, which they could check-out in person with their TA for feedback, if time permitted, or they could submit to be graded after the lab session ended. Check-outs were graded again on a zero to four GPA scale, but focused on evaluating the claim and evidence for the claim. Both grading scales are described in Table \ref{tab:grading-scales}.

\begin{table}[t]
\centering
\caption{Grading scales for lab notes and check-outs}
\label{tab:grading-scales}
\begin{tabularx}{\columnwidth}{@{}l X@{}}
\toprule
\textbf{Grade} & \textbf{Description} \\
\midrule
\multicolumn{2}{@{}l}{Notes grading scale (semester 1)} \\
\midrule
4 (A) & Notes were generally complete with appropriate reasoning. \\
3 (B) & Notes had one or more flaws or areas for improvement on data collection, evaluation, interpretation, and/or communication. \\
2 (C) & Major flaws, such as major limitations in the experimental design, uninterpretable data or figures, or data interpretation. \\
1 (D) & Several such major flaws. \\
0 (F) & Nothing was submitted. \\
\midrule
\multicolumn{2}{@{}l}{Check-out grading scale (semesters 2 and 3)} \\
\midrule
4 (A) & The claim is clearly articulated, the evidence supports the claim, and the notes indicate the students collected the evidence themselves. \\
3 (B) & One or more flaws or areas for improvement, such as the evidence being insufficient to support the claim, the evidence supporting multiple claims, or the claim itself being insufficient. \\
2 (C) & Major flaws, such as the claim not aligning with the evidence, major limitations in the experimental design, or uninterpretable data or figures. \\
1 (D) & Several such major flaws. \\
0 (F) & Nothing was submitted. \\
\bottomrule
\end{tabularx}
\end{table}

\subsection{Instructional conditions}
As described above, the course was divided into two conditions of lab sections: SALT and PEPPER. Versions of both labs are available at physport.org/curricula/thinkingcritically.

The SALT labs, previously described in Refs. \cite{smith_direct_2020, kalender_restructuring_2021}, were designed as open-ended labs intended to promote experimentation-based learning rather than demonstrate or teach physics concepts. In the first nine weeks of the course, students were given a set of experiments and broad goals each week. In groups, they set up or designed their own apparatus, collecting and analyzing their data with the guidance of a TA (some lab sections also had undergraduate learning assistants for support). Many experimentation decisions were left up to the students, with increasing freedom over time~\cite{kalender_restructuring_2021}. In the final three weeks of the course, students proposed and investigated their own research question, culminating in a final presentation where groups shared their findings with each other in a slideshow (semester 1) or poster (semesters 2 and 3) format. 

The experiments involved springs, pendulums, circuits, and other equipment and phenomena common to an introductory physics sequence. The equipment used in SALT labs is typical to most physics labs and represents a minimal cost to departments. Between semesters 1 and 2, the order of experiments in the SALT lab was changed. In semester 1, all of the mechanics experiments took place before the electricity and magnetism (E\&M) experiments. In semesters 2 and 3, one of the later E\&M experiments was moved towards the beginning of the course to promote inquiry and open-ended experimentation from the beginning of the course, and the remaining labs alternated between mechanics and E\&M experiments. The format of the presentations also changed between semesters. In semester 1, student groups gave 10 minute presentations to their peers about their projects. In semesters 2 and 3, students presented single-slide, digital ``posters'' and took turns presenting and interacting with each other's posters. The rest of the curriculum was unchanged.

The PEPPER labs followed the same experimentation-based framework and learning goals as the SALT labs, but replaced the lab equipment used with a tabletop cosmic ray muon detector adapted from the MIT CosmicWatch \cite{axani_cosmicwatch_2018}. Detectors were constructed from a printed circuit board, Raspberry Pi Pico, and Silicon Photomultiplier. The cost for one detector was approximately \$100, and each group was given access to at least one detector. The course started with an introduction to particle physics, muons, and the detectors themselves. The subsequent four lab sessions involved experiments focused on understanding and testing technical aspects of the detectors: how do we quantify uncertainty and precisely measure count rate, how do changes to the scintillator and trigger threshold affect the measured count rate, and how do we take measurements in coincidence mode? The final five lab sessions were student-led projects, with similar structure to those in the SALT lab (albeit using the muon detectors). Students could leave the lab rooms with their detectors, so long as they returned with them by the end of the scheduled lab session. The course culminated in a final presentation session that used the same format as that for the SALT labs.

In the first lab session, the TAs delivered a brief presentation to students about the role of muons in experimental particle physics intended to orient students to the lab activities they would carry out and emphasize the broad relevance of their work. These presentations introduced the standard model of particle physics, the history of muon detection, and included a cloud chamber demonstration. In semester 2, to further communicate that muon detection is relevant work to the scientific community, ``partner particle physicists'' were brought in for each lab section. The partner physicists were members of the physics department (faculty, postdocs, and graduate students) whose research is in experimental particle physics. Some of them chose to deliver the introductory presentation instead of the TA and all partner particle physicists connected the students' future lab activities with their own and broader particle physics research. They also attended the final lab sessions for students' presentations and gave a brief presentation commenting on the students' projects and connecting them, again, to their own and broader particle physics research. In semester 2, in response to technical detector issues in semester 1, students were given detailed instructions and warnings about handling the scintillators and silicon photomultipliers (SiPMs) and were also provided gloves while working directly with detector hardware. In addition to protecting these devices, these efforts were intentionally put in place to elevate the legitimacy of the equipment as ``real'' scientific hardware, simultaneously prompting authenticity and communicating scientific relevance. 

A total of 1,487 students enrolled in the course over both semesters. Students registered for one of 32 (semester 1), 21 (semester 2), or 32 (semester 3) lab sections, with up to three lab sections taking place simultaneously across three different lab rooms. Prior to the start of each semester, which lab sections would be designated as SALT or PEPPER was determined by the scheduled room assignment. A single room was chosen to be the PEPPER room and all sections assigned by the registrar to that room were PEPPER labs. The remaining sections were SALT. Students did not have access to section designations (i.e., lab conditions) when enrolling. Students were able to switch lab sections during the first week of classes as availability permitted. Across semesters 1 and 2, only five students switched between a SALT and PEPPER lab. Four went from SALT to PEPPER and one student switched from PEPPER to SALT. Because switching between sections was minimal, we believe this is unlikely to have impacted any outcomes, supporting our quasi-experimental design. In semesters 1 and 3, roughly 1/3 of the students were in a PEPPER condition lab and 2/3 were in a SALT condition lab. In semester 2, the proportion of students in a PEPPER condition lab was higher at nearly 1/2. 

\subsection{Memo assignment and Participants}
The instrument used to gather data on students' experiences with authenticity was an end-of-semester open-ended assignment asking students to write a ``Memo to future researchers,'' the same instrument used in \cite{oliver_student_2023}. The assignment asked students to ``write an informal letter to future students in this course about your experience and give recommendations to students who may conduct a similar final project as yours next semester.'' Specifically, it asked students to answer the following questions:
\begin{enumerate}
    \item Discuss your personal experience in the course overall (e.g., what did you learn this semester? Do you have any advice you would give them about the course, working with Colab, or teamwork?)
    \item Describe the final project you conducted in terms such that someone new can understand what you were doing. What was the research question? How did you answer it?
    \item Summarize what conclusions you drew from your results.
    \item Suggest ideas for how your project could continue in the future. What should a new student be thinking about? What should their goals for the project be?
\end{enumerate}
Although the memo asks students about their research question, it does not ask about whether they considered their activities to be real or authentic. 

A total of 1,420 students (95.5\%) completed the memo assignment and provided informed consent for use in research. 926 memos were completed by SALT students and 494 were completed by PEPPER students. Memos in both lab types averaged 22 sentences in length. The classes were comprised predominantly of first-year engineering students, though several dozen physics and biology students typically enroll each semester as well. Overall and within each lab type, enrollment was approximately balanced between women and men, and a small number of students identifying as non-binary.


\subsection{Codebook and human IRR}

Due to the high number of memo assignments completed by students, which consisted of over 30,000 sentences of text, we used a combination of human and machine coding techniques to analyze the data. We began by human coding a subset of the memos to establish reliability and to generate a set of training data.

We adapted the codebook developed by \citeauthor{oliver_student_2023} \cite{oliver_student_2023} (the full codebook with detailed descriptions of each code and how it was applied is provided in the Supplemental Material \cite{supplementalMaterial}). Since our goal was to analyze the memos for instances of \textit{direct authenticity}, (i.e., when students explicitly talk about their experience as authentic), we condensed their codebook by eliminating the \textit{Indirect authenticity} codes. Initial hand-coding with these codes indicated that they appeared extremely rarely in our data. This was expected, since these codes (relevant discovery, societal impact, collaboration with professional scientists, and publishable science) were not related to the curricular design of either SALT or PEPPER.  We also omitted ``Comparison to prior studies,'' applied when students replicated results of prior studies in their work \cite{oliver_student_2023}, from the \textit{Research components} codes for the same reason. The remaining \textit{Research components} codes (\textit{Failure}, \textit{Iteration}, \textit{Scientific practices}, and \textit{Decision making}), were retained, as these were all core components of the SALT and PEPPER curricular design. These codes were used to identify the prevalence of these activities in each lab type and to examine overlap with the \textit{direct authenticity} codes to determine which research components students associated with their authentic experience. Codes were not mutually exclusive in that a single sentence could receive multiple codes. For example, the sentence ``This project and overall course taught me that real science is iterative, messy, and requires both creativity and rigor.'' would be coded as \textit{Understanding real research}, \textit{Failure}, and \textit{Iteration}. 

Our initial code definitions were based on the definitions and examples provided in \citeauthor{oliver_student_2023} \cite{oliver_student_2023}. Starting with these, authors N.G.H. and M.V. led pairs of undergraduate and graduate researchers coding subsets of 10 memos each, then meeting collectively to discuss disagreements and construct common definitions. We sought to keep the meaning of the codes similar to the original codebook to facilitate later comparison, while also refining and clarifying the definitions to make our own application of the codes consistent. We subsequently added more specific inclusion and exclusion criteria over the course of our analysis. Once the codebook was established by the larger group, two authors (M.V. and N.G.H.) used it to code 55 memos totaling 1,225 sentences unseen by either coder to establish reliability.

We considered reliability at two scales: ``sentence-level'' and ``span-level.'' Sentence-level agreement considered whether two coders coded an individual sentence within a memo the same way or not. For span-level agreement, consecutive coded sentences were collapsed to a single ``span'' and any overlap between spans was considered agreement. Hence, span-level agreement asks whether both coders found the same passages, without penalty for placing the boundaries of the passage a sentence earlier or later. Span-level agreement is typically higher than sentence-level agreement because it forgives differences in passage boundaries. 

We calculated per-code Cohen's kappas \cite{cohen_coefficient_1960} at both scales, as well as an overall pooled kappa.  All codes except \textit{Did real research} reached a span-level $\kappa$ of at least 0.80, indicating ``nearly perfect'' \cite{landis1977measurement} agreement. The occurrence of \textit{Did real research} was low across the first several rounds of human coding, and did not appear in the 55 memos coded by M.V. and N.G.H. for IRR. Hence, agreement on that code was 100\% but no $\kappa$ could be computed. Due to the code's low prevalence, subsequent hand-coded excerpts were reviewed collectively in weekly group meetings. A summary of IRR statistics with bootstrapped confidence intervals is given in Table \ref{tab:irr}. 

\begin{table*}[htp]
\centering
\def\arraystretch{1.1}
\begin{tabularx}{\textwidth}{>{\hsize=1.2\hsize}Z
                              >{\hsize=1.0\hsize}Y
                              >{\hsize=1.0\hsize}Y
                              >{\hsize=1.0\hsize}Y
                              >{\hsize=.8\hsize}Y}
\hline \hline

\multicolumn{5}{l}{\textbf{Direct authenticity}} \\
\rowcolor[gray]{.9}[\tabcolsep]
Code & Sentence $\kappa$ [95\% CI] & Span $\kappa$ [95\% CI] & Spans (both / coder 1 / coder 2 only) & Memo \% agreement \\
\hline

\textbf{\textit{Did real research}} & n/a\textsuperscript{\dag} & n/a\textsuperscript{\dag} & 0 & 100\% \\ \hline
\textbf{\textit{Felt like a scientist}} & 0.86 [0.62--1.00] & 0.95 [0.84--1.00] & 10 (9 / 0 / 1) & 100\% \\ \hline
\textbf{\textit{Understanding real research}} & 0.78 [0.68--0.90] & 0.92 [0.83--0.98] & 26 (22 / 3 / 1) & 96.4\% \\ 
\hline
\rowcolor[gray]{.9}[\tabcolsep]
Any direct authenticity & 0.86 [0.79--0.93] & 0.95 [0.89--1.00] & 33 (30 / 2 / 1) & 96.4\% \\
\hline \hline

\multicolumn{5}{l}{\textbf{Research components}} \\
\rowcolor[gray]{.9}[\tabcolsep]
Code & Sentence $\kappa$ [95\% CI] & Span $\kappa$ [95\% CI] & Spans (both / coder 1 only / coder 2 only) & Memo \% agreement \\
\hline

\textbf{\textit{Scientific practices}} & 0.77 [0.73--0.81] & 0.90 [0.85--0.93] & 174 (146 / 15 / 13) & 100\% \\ \hline
\textbf{\textit{Failure}} & 0.81 [0.67--0.91] & 0.82 [0.72--0.90] & 40 (28 / 4 / 8) & 89.1\% \\ \hline
\textbf{\textit{Iteration}} & 0.83 [0.66--0.93] & 0.85 [0.68--0.96] & 19 (14 / 3 / 2) & 92.7\% \\ \hline
\textbf{\textit{Decision making}} & 0.83 [0.75--0.89] & 0.85 [0.76--0.92] & 51 (38 / 11 / 2) & 85.5\% \\ \hline \hline

\rowcolor[gray]{.9}[\tabcolsep]
\textbf{Overall (codes shown)} & \textbf{0.82 [0.78--0.85]} & \textbf{0.89 [0.86--0.91]} & \textbf{320 (257 / 36 / 27)} & \textbf{94.8\%} \\
\hline \hline

\multicolumn{5}{l}{\footnotesize \textsuperscript{\dag}Neither coder used \textit{Did real research} in either round, so $\kappa$ cannot be computed.} \\

\end{tabularx}
\caption{\label{tab:irr} Interrater reliability across 55 memos/1,225 sentences. Cohen's $\kappa$ is reported at the sentence and span levels with 95\% bootstrap confidence intervals resampling memos 2000 times. Spans columns give the total number of coded spans, with the number coded by both coders, by M.V. only, and by N.G.H. only in parentheses. Memo \% agreement is the percent of memos on which the coders agreed on the code's presence.}
\end{table*}

Disagreements in application of the \textit{direct authenticity} codes most commonly regarded which code to apply rather than whether one applied at all. For example, after initial disagreement we determined that sentences such as ``Throughout this course, I have learned much about what it means to be a scientific researcher and to do more than just follow instructions'' would be coded as \textit{Felt like a scientist} rather than \textit{Understanding real research} because of the use of the noun ``researcher.'' 

Between the group coding sessions and the coding conducted by authors M.V. and N.G.H., 80 memos were coded to consensus. Having established reliability across the codebook, M.V. coded an additional 120, resulting in a total of 200 hand-coded memos intended for use as training data for machine coding. The memos analyzed were chosen randomly. Across 200 coded memos, composed of 4,498 sentences, application of codes was generally imbalanced at the sentence level. For example, even though 25\% of memos contained the code \textit{Understanding real research}, the code was typically only applied to one or two sentences per memo; thus, it only occurred in 1.2\% of all sentences. \textit{Did real research} was the rarest, occurring in only 5 sentences. Meanwhile, \textit{Scientific practices} was common, occurring in every memo and coded in 28.6\% of sentences.

After this process of hand-coding, there remained 1,220 uncoded memos consisting of 26,445 individual sentences. This translates to 26,445 code application decisions per code, or approximately  $26,445 \text{ sentences} \times 7 \text{ codes} \approx 150,000$ individual decisions would have been made by a human coder if this process were done by hand. To expedite the application of the codebook to these remaining memos, we turned to contemporary large-language model (LLM) methods with human-in-the-loop processing.


\subsection{Human-in-the-loop and BERT coding}

The 200 hand-coded memos were split into a development set (120 memos) and held-out test set (80 memos). To supplement the development set for the direct authenticity codes, which tended to be rarer than the others, an additional 80 randomly drawn memos were coded for \textit{Did real research}, \textit{Felt like a scientist}, and \textit{Understanding real research}, expanding the development set for those three codes to 200 memos. The test set remained the same 80 memos for all codes and was not used for development. During development, we set a performance criterion of $\kappa \geq 0.80$ per-code at the span level under stratified 4-fold cross-validation on the development set, which we based on the level of human agreement achieved during IRR.

Several features of this dataset and codebook made common methods of machine coding in PER \cite[e.g.,][]{fussell_comparing_2025, odden_using_2024_2} untenable. The variation of meaning within individual codes (see the codebook in the Supplemental Material \cite{supplementalMaterial}) and the infrequency with which they occurred made it difficult to train a classifier using the 200 hand-coded memos that yielded satisfactory performance. We therefore turned to an approach leveraging LLMs (accessed through an institutional gateway) and prompt-engineering to improve performance. We used a two-stage multi-agent pipeline in which one LLM (GPT 4.1 mini) identified candidate passages for each code and a second (Kimi K2.5) verified them against the codebook using few-shot prompts whose exemplars were retrieved via cosine similarity from a human-curated exemplar bank. However, this setup remained below our desired threshold of performance for fully automated coding. 

We transitioned to a ``human-in-the-loop'' approach to code the remaining memos, in which the same two-stage multi-agent pipeline flagged candidate spans that a human could then accept or reject as belonging to a particular code. In this setup, the LLM acted as a filter eliminating sentences that very clearly did not belong to a code, while letting a human judge the borderline cases. To achieve this, LLM prompts were revised and optimized for recall: the proportion of positive cases the model correctly identifies (see the Appendix for prompt text). We revised the prompts to achieve a recall of $\geq95\%$ for each code at the span level under stratified 4-fold cross-validation, while also maintaining some precision to avoid overwhelming the human reviewer. Such high recall increased the frequency of false positives. Using this pipeline on the 1,220 uncoded memos resulted in just over 2,000 spans per code for \textit{Did real research}, \textit{Felt like a scientist}, \textit{Understanding real research}, \textit{Failure}, \textit{Iteration}, and \textit{Decision making} to review (\textit{Scientific Practices} was handled separately --- see Section \ref{subsec:sciprac_coding}). This totaled 13,524 total decisions for the human reviewer, which reduced the total that would have been required without the LLM by about 90\% . 

A researcher (M.V.) accepted or rejected each span suggested by the LLM by hand. Approximately 3,000 new positive examples were identified, while about 10,000 spans were rejected. The content of the flagged passages showed good face validity, as most spans were plausible instances of their indicated code. Rejected candidates tended to be near-misses rather than clearly unrelated text. Still, to assess more definitively how exhaustive our search was, we leveraged our newly coded data to train a more conventional text classifier (as in Ref.~\cite{fussell_comparing_2025}). Human review had given us many more positive examples per code and thousands of rejected edge cases. Together with the original 120 fully coded development memos, these gave us more signal and less class imbalance than we had at the outset. 

We fine-tuned DeBERTa-v3-large \cite{he2021debertav3} as a binary sentence classifier. For the purposes of gathering missed positives, at this point we collapsed the \textit{direct authenticity} codes into one category, which we could later sort into subcodes by hand. Models were trained on human-coded and human-reviewed sentences and used to rank all as-yet unreviewed sentences by predicted probability of belonging to a code. M.V. reviewed the results in rank order by predicted probability and confirmed true positive examples by hand. We reviewed \textit{direct authenticity} candidates until their model-assigned probabilities reached less than 0.1\%; at that point a new positive example had not been identified in several hundred sentences, indicating that exhaustion had been reached for these codes. The same was done for \textit{Iteration}, and \textit{Decision making}. \textit{Failure} was reviewed until model-assigned probabilities were less than 1\% because the probabilities did not decrease as rapidly, though based on the fact that the final 147 sentences reviewed did not include a positive instance we believe this code too was approaching exhaustion. 

The final set of coded data was reviewed again by M.V. to identify errors or mis-coded excerpts. Regarding the results of machine coding, we reiterate that every positive instance of a code in our final data set was identified as positive by a human. Any error in the ``true'' number of occurrences of a code due to the machine coding process would result in \textit{under-counting}, since positive results not coded by the LLM were never seen by the human. Accounting for this potential error would systematically shift our counts \textit{upward}. However, based on the results of the BERT review we believe this error is minimal. 

As a final piece of evidence to support this claim, we fine-tuned DeBERTa-v3-large as a binary sentence classifier for the codes direct authenticity (Did real research, Felt like a scientist and Understanding real research collapsed into one label), Felt like a scientist, Understanding real research Failure, Iteration and Decision making using all \emph{but the original 80 held-out memos}, which were never used at any point in training. Performance was estimated with 4-fold cross-validation stratified by code presence. Cross-validated sentence-level Cohen's $\kappa$ was 0.82 (direct authenticity), 0.78 (Felt like a scientist), 0.75 (Understanding real research), 0.80 (failure), 0.82 (iteration) and 0.88 (decision making); on the unseen holdout, $\kappa$ was 0.81, 0.77, 0.83, 0.92, 0.85 and 0.86 respectively. All of these values are comparable to the human IRR reported in Table \ref{tab:irr}. The model's strong performance on the unseen holdout indicates that it generalized beyond its training memos, supporting its use to rank unreviewed sentences. Combined with the exhaustion checks, which ended in long runs of unconfirmed candidates, we believe few positives remain unidentified in the corpus.

\subsection{\label{subsec:sciprac_coding}Scientific practices coding}
Instances of the code Scientific practices were seen at a much higher prevalence than all other codes. The prompt-based LLM pipeline flagged 7,905 candidate spans across 1,220 uncoded memos; the next highest was 2,911 (Understanding real research). Since we were primarily interested in 1) whether a memo contained the code at all and 2) whether the occurrence of the code overlapped with one of the Direct authenticity codes, we determined that we would not review every candidate span. To achieve the first goal, we reviewed spans within a memo, and if one span in a memo was confirmed as a Scientific Practice, we stopped reviewing and moved on to the next memo. This gave us an overall prevalence of Scientific Practices at the memo level, which (as was the case in the training data) occurred at a rate of 100\%. To achieve the second goal, we re-reviewed the set of confirmed Direct Authenticity spans and coded those for instances of Scientific Practices. Those results are shown in Fig. \ref{fig:saltvspepper_rc}.

\subsection{Estimating uncertainty}
To address RQ1, results section \ref{subsec:DA} presents estimates of code prevalence at the memo level for each Direct Authenticity code. There are three primary sources of error that can affect these estimates: 1) Retrieval (true positives that were never sent to humans to review); 2) Adjudication (human coding error typical to IRR); and 3) Sampling (binomial variability). We have already argued that 1) is negligible due to our checks on exhaustion. In the Appendix, we argue that 2) is systematic rather than statistical. Hence, we report estimates of coding prevalence based on 3) with error bars giving 95\% Wilson score intervals that reflect sampling variability alone. Pearson $\chi^2$ tests are used to assess whether the probability of a memo containing each Direct Authenticity code differs between SALT and PEPPER. A statistically significant result indicates that the difference in coding prevalence exceeds what sampling variation would plausibly produce. In the Appendix, we further argue that the systematic error induced by human coding would only tend to make such a difference larger, meaning that this systematic offset cannot erase a statistically significant result. 

To address RQ2, in results section \ref{subsec:RC} we gauge which research components students associated with authentic experiences by examining the overlap of Direct Authenticity codes with Research Component codes. We approximate the analysis conducted in \cite{oliver_student_2023} by counting memos in which a Research Component code occurs within $\pm1$ sentence of a Direct Authenticity code. This gives an indication of which aspects of students' experience they were talking about when they brought up authenticity. We do not perform statistical testing on these overlapping proportions, but rather use them descriptively; hence, we do not estimate confidence intervals on their values. Results section \ref{subsec:RC} does provide estimates of code prevalence at the memo level for each Research Component code with 95\% Wilson interval, though this is not the primary focus of this section.

\section{\label{sec:Results}Results}

\subsection{\label{subsec:DA}Authenticity in PEPPER and SALT}

\begin{figure*}
    \centering
    \includegraphics[width=1\linewidth]{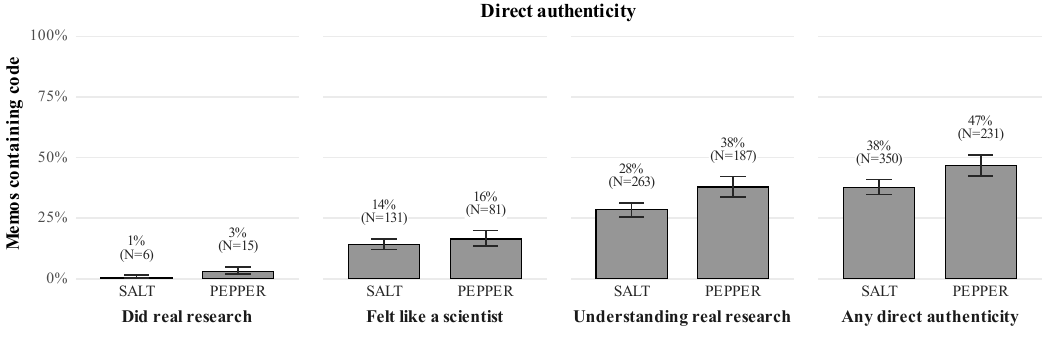}
    \caption{Proportion of memos containing each Direct authenticity code with error bars representing 95\% Wilson intervals. Understanding real research was coded in a higher proportion of memos in PEPPER than SALT, a difference of 9.5 percentage points, and there was also an overall higher proportion of direct authenticity in PEPPER than SALT, a difference of 9.0 percentage points. Memos with Did real research were also more prevalent in PEPPER than SALT, but so few memos received this code it is not practically meaningful.}
    \label{fig:saltvspepper_da}
\end{figure*}

\begin{table*}[htbp]
\centering
\caption{Share of memos containing each direct-authenticity code, by condition. Condition columns give the percentage of memos with a 95\% CI. Differences are PEPPER $-$ SALT in percentage points, with Bonferroni-adjusted 95\% CIs across the four comparisons. Test statistics are from Pearson $\chi^2$ tests ($df=1$) comparing PEPPER with SALT, with Holm-corrected $p$ values for the same four comparisons and compared against the unadjusted $\alpha=.05$.}
\label{tab:da_salt_pepper}
\begin{tabularx}{\textwidth}{>{\hsize=1.45\hsize}Z
                              >{\hsize=1.18\hsize}Y
                              >{\hsize=1.18\hsize}Y
                              >{\hsize=1.29\hsize}Y
                              >{\hsize=0.42\hsize}Y
                              >{\hsize=0.48\hsize}Y}
\toprule
Code & SALT ($N=926$) & PEPPER ($N=494$) & Difference (pp) & $\chi^2$ & $p$ \\
\midrule
Did real research           & 0.6\% [0.3, 1.4]    & 3.0\% [1.8, 4.9]    & $+$2.4 [0.6, 5.0]    & 12.61 & 0.001 \\
Felt like a scientist       & 14.1\% [12.1, 16.5] & 16.4\% [13.4, 19.9] & $+$2.2 [$-$2.6, 7.5] & 1.28  & 0.257 \\
Understanding real research & 28.4\% [25.6, 31.4] & 37.9\% [33.7, 42.2] & $+$9.5 [2.9, 16.1]   & 13.30 & 0.001 \\
\addlinespace
Any direct authenticity     & 37.8\% [34.7, 41.0] & 46.8\% [42.4, 51.2] & $+$9.0 [2.1, 15.8]   & 10.71 & 0.002 \\
\bottomrule
\end{tabularx}
\end{table*}

To answer our first research question, we compare proportions of memos containing \textit{Direct authenticity} codes across SALT and PEPPER. Figure \ref{fig:saltvspepper_da} shows the total count and percentage of memos containing each code and an aggregate count of memos that contained any type of direct authenticity. In total, 37.8\% of SALT ($N=350$; 95\% CI [34.7\%, 41.0\%]) and  46.8\% of PEPPER ($N=231$; 95\% CI [42.4\%, 51.2\%]) memos contained at least one instance of a direct authenticity code. 

The subcode \textit{Understanding real research} was most commonly applied in both SALT (28.4\%; $N=263$; [25.6\%, 31.4\%]) and PEPPER (37.8\%; $N=187$; [33.7\%, 42.2\%]). Examples of understanding real research included gaining a better idea of how research is conducted, how science works, and what experimental physics is like:

\begin{quote}
``It’s a hands-on class that gives you a real sense of how scientific research is done, including the trial and error, uncertainty, and creative problem-solving that go into designing and analyzing experiments.'' (PEPPER)
\end{quote}

\begin{quote}
``One thing I learned is that experimental physics is much more challenging than I thought it would be, not only because you have to come up with your own experiments, but also because venturing into new territory means running into a lot of problems with equipment, your experimental design, and many other aspects of a scientific endeavour.'' (SALT)
\end{quote}

\begin{quote}
``First off, this class really changed how I think about research.'' (SALT)
\end{quote}

The code \textit{Felt like a scientist} was the next most commonly applied across both SALT (14.2\%; $N=131$; [12.0\%, 16.5\%]) and PEPPER  (16.4\%; $N=81$; [13.4\%, 19.9\%]). In these codes, students described learning to think and act like a scientist, or that the things they learned in the class will be beneficial to their future as a researcher:

\begin{quote}
``Physics 1110 taught me what it means to be a researcher and how to properly do experiments, but more than that, it taught me to be creative and never give up on a failing experiment.'' (SALT)
\end{quote}

\begin{quote}
``This semester was not just about labs and coding; it was about thinking and working like a physicist.'' (PEPPER)
\end{quote}

\begin{quote}
``I learned how to think like a physicist and turn what we are learning about into an experimental process.'' (PEPPER)
\end{quote}

Lastly, \textit{Did real research} was least commonly applied in both SALT (0.6\%; $N=6$; [0.3\%, 1.4\%]) and PEPPER (3.0\%; $N=15$; [1.8\%, 5.0\%]). Examples included:

\begin{quote}
``This was my first time actually doing research in physics.'' (SALT)
\end{quote}

\begin{quote}
``The hum of machinery, the bright yellow caution signs, and the feeling that we were suddenly doing real physics instead of neatly-packaged labs.'' (PEPPER)
\end{quote}

\begin{quote}
``This course gives you a rare chance to design and carry out your own research, and that's something truly special.'' (PEPPER)
\end{quote}

Table \ref{tab:da_salt_pepper} reports the results of Pearson $\chi^2$ tests comparing the proportions of memos in SALT and PEPPER with each direct authenticity code. The difference in proportion of memos coded as \textit{Felt like a scientist} between SALT and PEPPER was not statistically significant ($\chi^2=1.28$, $p=0.257$). \textit{Understanding real research} was coded in a higher proportion of memos in PEPPER than SALT, a difference of 9.5 percentage points ($\chi^2=13.30$, $p=0.001$). The lower limit of the simultaneous 95\% CI indicates the difference exceeds 2.9 percentage points with at least 95\% confidence. There was also an overall higher proportion of direct authenticity in PEPPER than SALT, a difference of 9.0 percentage points ($\chi^2=10.71$, $p=0.002$). With at least 95\% confidence, the difference exceeds 2.1 percentage points. Memos with Did real research were also more prevalent in PEPPER than SALT ($\chi^2=12.61$, $p=0.001$), but so few memos received this code it is not practically meaningful.



\subsection{\label{subsec:RC}Activities associated with authenticity}

\begin{figure*}
    \centering
    \includegraphics[width=1\linewidth]{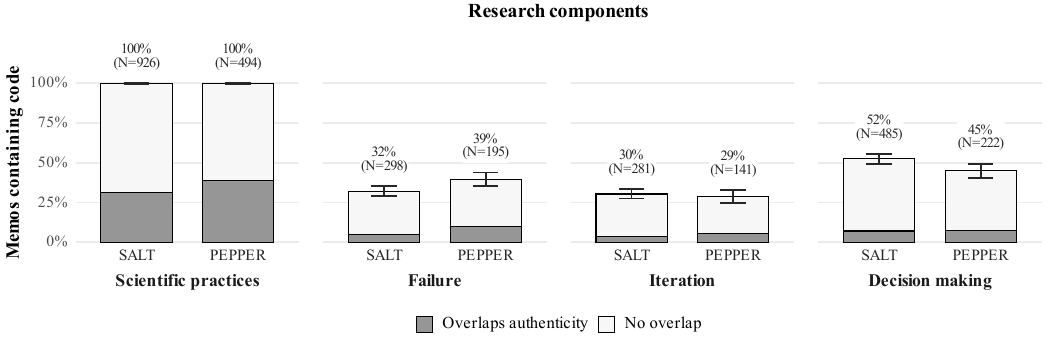}
    \caption{Proportion of memos containing each Research components code, with error bars on total prevalence representing the 95\% Wilson interval. The shaded portion of the bar represents the subset of the memos when the research component occurs within $\pm 1$ sentence of a Direct authenticity code, used to approximate which aspects of the experience students were discussing when they brought up authenticity. This is used descriptively and we therefore did not estimate confidence intervals for the shaded regions.}
    \label{fig:saltvspepper_rc}
\end{figure*}

\begin{table*}[htbp]
\centering
\caption{Co-occurrence of research components with direct authenticity, by condition. A memo is counted when the research component occurs within $\pm 1$ sentence of a Direct authenticity code. The same counts are expressed two ways: as a share of memos containing direct authenticity (SALT $N_{DA}=350$, PEPPER $N_{DA}=231$), and as a share of all memos (SALT $N=926$, PEPPER $N=494$). Categories are not mutually exclusive, as a memo may contain several components. ``None'' counts memos containing direct authenticity with no research component nearby.}
\label{tab:within_da_salt_pepper}
\begin{tabularx}{\textwidth}{>{\hsize=1.70\hsize}Z
                              >{\hsize=0.95\hsize}Y
                              >{\hsize=0.95\hsize}Y
                              >{\hsize=0.85\hsize}Y
                              >{\hsize=0.85\hsize}Y
                              >{\hsize=0.85\hsize}Y
                              >{\hsize=0.85\hsize}Y}
\toprule
 & \multicolumn{2}{c}{$N$ overlapping with dir. auth.} & \multicolumn{2}{c}{\% of dir. auth. memos} & \multicolumn{2}{c}{\% of all memos} \\
\cmidrule(lr){2-3}\cmidrule(lr){4-5}\cmidrule(lr){6-7}
Research component & SALT & PEPPER & SALT ($N_{DA}=350$) & PEPPER ($N_{DA}=231$) & SALT ($N=926$) & PEPPER ($N=494$) \\
\midrule
Scientific practices & 281 & 188 & 80.3 & 81.4 & 30.3 & 38.1 \\
Failure              & 48  & 48  & 13.7 & 20.8 & 5.2  & 9.7  \\
Iteration            & 32  & 28  & 9.1  & 12.1 & 3.5  & 5.7  \\
Decision making      & 66  & 38  & 18.9 & 16.5 & 7.1  & 7.7  \\
\midrule
None                 & 47  & 32  & 13.4 & 13.9 & 5.1  & 6.5  \\
\bottomrule
\end{tabularx}
\end{table*}

To answer our second research question, we examine the overlap between instances of sentences labeled as Direct authenticity and those coded as Research components. The counts of memos with at least one such overlap are indicated as gray bars in Fig. \ref{fig:saltvspepper_rc}. Table \ref{tab:within_da_salt_pepper} summarizes these values and also reports the probability that a memo with a direct authenticity code has the code within $\pm$1 sentence of a research component code. This gives insight into the question: when students were talking about authenticity, what (if any) research component were they discussing?

The most common research component co-occurring with Direct authenticity codes was Scientific practices. Scientific practices co-occurred with a Direct authenticity code in 30.3\% ($N=281)$ of SALT memos and 38.1\% ($N=188$) PEPPER memos. Of memos containing a direct authenticity code, that code co-occurred with scientific practices 82.3\% of the time in SALT and 83.5\% of the time in PEPPER. Examples of such co-occurrences were:

\begin{quote}
``Another thing I noticed about this course is that it is more focused on the data analysis and statistical side of physics. I think that this sort of reflects what an actual research experience would be like.'' (PEPPER)
\end{quote}

\begin{quote}
``PHYS 1110 is less about memorizing formulas and more about learning how to think like an experimental physicist. That means designing your own experiments, making sense of unpredictable data, and learning to ask better questions along the way.'' (PEPPER)
\end{quote}

Direct authenticity co-coding with Failure, Iteration, and Decision-making all occurred in 5\%-10\% of all memos. In memos containing direct authenticity, Failure co-occurred at a rate of 13.7\% in SALT and 20.8\% in PEPPER; Iteration at 9.1\% in SALT and 12.1\% in PEPPER; and Decision making at 18.9\% in SALT and 16.5\% in PEPPER. Examples include:

\begin{quote}
``Anyway, I hope you have a great time in 1110 and remember, if things don’t work, just remember that that just shows you’ve become a real physicist.'' (SALT, Failure)
\end{quote}

\begin{quote}
``As a new student you need to be thinking about not only your experiment but also about the future experiments to follow it. In doing this you can become a better researcher.'' (SALT, Iteration)
\end{quote}

\begin{quote}
``Throughout the semester, you will learn from this course how to conduct your own research without the constraint of any particular topic, method, or specific goal. Therefore, it is entirely up to you to choose something that is of genuine interest. Though we are expected to know how to have these experimental researching skills for other courses, this is the only class that allows you the opportunity to learn those skills.'' (PEPPER, Decision making)
\end{quote}

Total counts of each research component code with 95\% CI are also shown in Fig. \ref{fig:saltvspepper_rc}. Scientific practices appeared in 100\% of SALT memos ($N=926$; [99.6\%, 100\%]) and 100\% of PEPPER memos ($N=494$; [99.2\%, 100\%]). Decision making was the next most common, occurring in 52.4\% of SALT memos ($N=485$; [49.2\%, 55.6\%]) and 44.9\% of PEPPER memos ($N=222$; [40.6\%, 49.4\%]). Failure occurred in 32.2\% of SALT memos ($N=298$; [29.2\%, 35.3\%]) and 39.5\% of PEPPER memos ($N=195$; [35.3\%, 43.8\%]), while Iteration occurred in 30.4\% of SALT memos ($N=281$; [27.5\%, 33.4\%]) and 28.5\% of PEPPER memos ($N=141$; [24.7\%, 32.7\%]). We did not conduct tests of statistical significance on these counts, as they were not pertinent to our research questions.

\section{\label{sec:Discussion}Discussion and Conclusions}
This study extends our prior work on how broad relevance affects student outcomes in introductory physics labs. We compared two conditions that systematically vary in relevance: SALT labs, whose concepts and apparatus are typical of introductory physics and have little relevance beyond the classroom, and PEPPER labs, whose concepts and apparatus apply to experimental particle physics research. Previously, we found no differences between SALT and PEPPER students in critical thinking, self-efficacy, perceived agency, belonging, or recognition \cite{markert2026cure}. Here, we compare student responses on an open-ended ``Memo to Future Researchers'' assignment to study the impact of broad relevance on student experiences with authenticity. 

Students in SALT and PEPPER did not feel that they engaged in real research. By the standards of novel discovery and relevance, this is true. Yet nearly half the students across both lab sections indicated that their experience was authentic in other ways, such as making them feel and think like scientists, teaching them how the research process works, and allowing them to participate in a simulation of real research. This finding is similar to the result of \citeauthor{rowland_we_2016} \cite{rowland_we_2016}, who concluded that their experimentation-based lab showed students ``how a laboratory runs, how research is done, and what scientists do in their everyday jobs'' even though it did not engage students in novel research \cite{rowland_we_2016}.

Overall, we find a higher proportion of PEPPER memos were coded with a Direct Authenticity code than SALT, a small but statistically significant difference of 9.0 percentage points. This difference was primarily driven by the higher proportion of PEPPER students who reported Understanding real research, as students in both labs reported feeling like a scientist at statistically indistinguishable levels. We therefore infer that systematically varying lab activities to increase their relevance to contemporary physics research has a small effect on students feeling that they understand real research, but we observe no evidence of an effect on students feeling like scientists. For instructors who hold students’ understanding of real research as a priority, a shift of this magnitude may be a reasonable return for the effort of redesigning their introductory labs. The evidence from this study and our prior work \cite{markert2026cure}, however, indicates that SALT and PEPPER were comparable across most measured outcomes, calling into question the case for altering the context of introductory labs to make them more broadly relevant. This is consistent with prior work finding limited effects of broad relevance on student outcomes \cite{rowland_we_2016, ballen_discovery_2018, hebert2021open, lansverk2020comparing}.

\subsection{Relation to CUREs}

In our prior work, the claims we could make about the impact of broad relevance were limited by the fact that neither SALT nor PEPPER was a true CURE. There was always a chance that we did not have ``enough'' broad relevance to see an impact. Part of our motivation for using the ``Memo to future researchers'' assignment to measure authenticity in this study was that it would allow us to discuss our findings in the context of C-PHLARE, the large physics CURE that administered the same assignment \cite{oliver_student_2023}. We therefore based our codebook on the one published in \cite{oliver_student_2023} and analyzed our memos as similarly as possible. We cannot be certain that we applied the codebook exactly as they did, but by providing a detailed codebook and numerous exemplars in the Supplemental Material \cite{supplementalMaterial}, we aim to show that our fidelity to the original is sufficient for comparisons of broad trends to be reasonable.

Whereas C-PHLARE engaged students in a variety of activities categorized as indirect authenticity (doing relevant discovery, having societal impact, collaborating with professional scientists, and publishing papers), students in SALT and PEPPER did none of these by design. Yet looking across Figs.~\ref{fig:boulder_codes}--\ref{fig:saltvspepper_rc}, the total \textit{direct} authenticity is similar for SALT, PEPPER, and C-PHLARE. However, the nature of the direct authenticity students reported differed across the studies. Nearly none of the students in SALT or PEPPER reported doing real research, whereas this was the most significant source of direct authenticity reported in C-PHLARE. Meanwhile, students in SALT and PEPPER primarily reported understanding real research and feeling like scientists. This difference is most pronounced in the Felt like a scientist category, where 1\% of students in C-PHLARE reported feeling like scientists, compared with 15\% of students in SALT and PEPPER.

These trends are reminiscent of the results of several studies cited in Section~\ref{sec:Background}. In a direct comparison between a CURE and an experimentation-based lab, \citeauthor{rowland_we_2016} assert that the ``two very different laboratory programs'' \textit{both} allow students to ``find an authentic science experience'' \cite{rowland_we_2016}. \citeauthor{hay2001constructivism} compared outcomes from students in two summer camps: one designed for students to participate in real research and another designed to simulate real research \cite{hay2001constructivism}. They conclude that the participatory model ``is not necessarily more authentic'' than the simulated version, but that students in the different conditions participate in authentic activities ``to different degrees and for different reasons.'' They reject the notion that ``real'' research is inherently ``more authentic'' and instead focus on the measurable impacts the conditions had on student learning and attitudes.

The simulated research group in \citeauthor{hay2001constructivism} was able to ``take ownership and engage in all aspects of the problem-solving process,'' whereas the participatory group followed more closely guided instructions. Similarly, SALT and PEPPER students have ownership of their projects and are free to fail and iterate, whereas in C-PHLARE ``the research that students participated in was designed to not have a high probability of failure'' and ``most major decisions were made by the instructional team beforehand'' \cite{oliver_student_2023}. Still, the overlap between these research component codes and occurrences of direct authenticity in SALT and PEPPER was low, indicating that students were not typically discussing these aspects of the class when they discussed authenticity. More in-depth analysis would be required to understand the links between these ideas.

The hands-on experimentation in SALT and PEPPER may also have contributed to the observed differences from C-PHLARE. C-PHLARE was run during the COVID-19 pandemic and was based around data analysis and coding, whereas SALT and PEPPER students used hands-on equipment in addition to data analysis and coding. In a prior study comparing student attitudes toward authentic research in a wet lab as compared to authentic research analyzing data on a computer, \citeauthor{munn_how_2017} found that students in the wet lab considered their experience to be more ``real'' \cite{munn_how_2017}. The authors state that students viewed science as ``more about manipulation of equipment and tools'' than about ``analysis of data to generate ideas'' \cite{munn_how_2017}. This prevailing view of what science is about could have served to make students in SALT and PEPPER more likely to feel like scientists.  Further, because CUREs rely on legitimate peripheral participation, the tasks students perform related to the research are typically simple \cite{corwin_modeling_2015}. This literature is well trodden, but CUREs are not actually situated in a research context; they take place within a classroom environment. Combined with the task being coding, this may push the experience too far toward feeling like school and away from feeling like science \cite{hutchison2008epistemological}.

The different depictions of authenticity across the memos emphasize that more work is needed to understand which lab design elements contribute to different aspects of the student experience, so that instructors can tailor curricular decisions to their context, resources, and students' needs. Within the SALT/PEPPER comparison, boosting broad relevance alone had little relation to reports of authenticity, and in a prior study did not impact a variety of other measured outcomes \cite{markert2026cure}. Compared to C-PHLARE, in which students did real research \cite{oliver_student_2023}, the most prevalent direct authenticity code was ``did real research.'' And yet, taking part in ``real'' research is clearly no guarantee of outcomes such as feeling like a scientist. Meanwhile, even though novel discovery and societal impact were stripped from SALT and PEPPER, feeling like a scientist and understanding real research made up the bulk of the authenticity students reported.  The theoretical underpinnings for why this is the case are made clear by ample literature on authenticity in science \cite{hutchison2008epistemological} and are reinforced by the results presented here.

\subsection{Limitations and future work}

Because the memo prompt did not ask students whether the lab felt like authentic research (a deliberate choice to avoid biasing students toward agreement), identifying instances of authenticity required interpretive judgment on our part. Although we attempted to exclude ambiguous cases during coding, we cannot be certain that our application of a code always matched the meaning a student intended. We assumed throughout this discussion that our code applications do generally correspond to a student's intended meaning, and interpreted our results as such. To allow readers to assess that correspondence for themselves, numerous exemplars are offered in the Supplemental Material \cite{supplementalMaterial}. We also reiterate that although we attempted to analyze our data with as much fidelity to \citeauthor{oliver_student_2023} \cite{oliver_student_2023} as possible, we cannot say for certain how well-aligned our coding schemes were. To best understand the relative benefits of different lab formats, it is critical for future work to employ controlled study designs with common instruments rather than focusing on student data from individual courses.

In addition, the Memos to Future Researchers were assigned as at-home reflection exercises. The proliferation of generative artificial intelligence (GenAI) tools during the period of study means that some students may have used these tools to generate their responses. Our controlled study can assume consistent use of GenAI tools across conditions, meaning that the differences between conditions represent meaningful differences in experiences. Similarities between conditions, however, may mask underlying differences in students' experiences due to students offloading their work to GenAI. Future work should evaluate the fidelity of data collected through at-home assignments.

Future studies may also build on our work by studying other introductory lab populations and testing experimental contexts other than particle physics to boost relevance. Understanding how and for whom different lab curricula are expected to impact learning outcomes is essential for supporting instructors and the broad range of students taking introductory physics labs.

\begin{acknowledgments}
Alessandra Boncaldo for supporting the development of prompts used in the LLM coding pipeline. Alexandra Werth and the Cornell Discipline-based Education Research community for feedback on this manuscript. We also appreciate the support of the TAs and students who participated in the courses. So many other people. This material is based upon work supported by the National Science Foundation Grant No. PHY-2310035. We also acknowledge support from the Cornell Nexus Scholars program.

M.V. led the writing of the manuscript and the data analysis. N.G.H. and C.S. led the data collection and implementation of the course materials. All authors reviewed and edited the manuscript.
\end{acknowledgments}

\appendix

\section{Link to code}\label{sec:python_code}
The prompts used in the LLM coding and the final trained BERT models are available at \url{https://github.com/mverostek/SALT_PEPPER_Authenticity}.

\section{Non-differential misclassification}\label{sec:misclassification}
Non-differential misclassification occurs when the probability of misclassifying a variable is the same regardless of the value of another variable. \cite{bross1954misclassification, newell1962errors}. For a binary exposure (e.g., SALT or PEPPER) and a binary outcome (e.g., code or no code applied to a memo), non-differential misclassification is expected, on average, to bias the effect estimate toward the null, provided errors are independent and the classification is better than chance \cite{jurek2005proper}. We assume coding errors are non-differential with respect to condition, meaning the probability that a code is wrongly applied or missed is the same for SALT and PEPPER memos. Under this assumption, and provided coding is better than chance, misclassification of the outcome is expected on average to bias the estimated SALT-PEPPER difference toward the null \cite{jurek2005proper}. This is the same assumption made in calculations of systematic uncertainty in large language models in prior PER literature \cite{fussell_comparing_2025}.

The proof of this phenomenon is sketched out below in the context of our coding scheme. Assume a code has been applied to a set of $N$ memos. Let $\hat{p}$ be the observed proportion of true positive memos as judged by a human coder in this instance. This estimate is subject to random variability due to sampling error. Let the expectation value of $\hat{p}$ be $\Em$ such that $E[\hat{p}] = \Em$, meaning that over many applications of the same coding procedure on different student memos the measured prevalence of a code converges to $\Em$. Assuming that the human coder makes systematic errors in their coding, the measured prevalence will be offset from the ``true'' prevalence of the code $\Et$. 

As defined in \cite{fussell_comparing_2025}, the true positive rate (sensititivity) and the false positive rate of the human coder are defined as $P_1$ and $P_2$ respectively, where

\begin{equation}
P_1 \;=\; \frac{\mathrm{TP}}{\mathrm{TP}+\mathrm{FN}},
\qquad
P_2 \;=\; \frac{\mathrm{FP}}{\mathrm{FP}+\mathrm{TN}}.
\label{eq:defs}
\end{equation}

Moreover, the true prevalence is given by $\Et = (\mathrm{TP}+\mathrm{FN})/N$ while the measured prevalence $\Em = (\mathrm{TP}+\mathrm{FP})/N$ (note that these correspond to $E_H$ and $E_c$ in \cite{fussell_comparing_2025}, where those subscripts distinguished human (perfect) from computer (imperfect) coding). Rearranging these equations gives, 

\begin{equation}
\;\Em \;=\; \Et P_1 \;+\; (1-\Et) P_2.
\label{eq:forward}
\end{equation}

Equation \eqref{eq:forward} is deterministic. Coding error therefore comes in as a \textit{systematic} displacement of $\Em$ from $\Et$ rather than as variability in $\Em$ itself. Put another way, the sampling error reflects variability around the observed proportion of memos coded ($\hat{p}$), which given more and more measurements would tend toward $\Em$, the right hand side of \eqref{eq:forward} --- \textit{not} $\Et$ itself. Recovering $\Et$ would require the error rates to be known or estimated in order to calculate the systematic offset.

However, even without knowing $P_1$ and $P_2$, we can show that under the non-differential misclassification assumption the systematic displacement always leaves the true difference in prevalence at least as large as the measured difference. Expanding \eqref{eq:forward} and collecting the $\Et$ terms,

\begin{equation}
\Em \;=\; \Et\,(P_1 - P_2) \;+\; P_2 ,
\end{equation}

so that

\begin{equation}
\Et \;=\; \frac{\Em - P_2}{P_1 - P_2}.
\label{eq:inverse}
\end{equation}

The denominator of Eq. \ref{eq:inverse} $P_1 - P_2$ is the ``Youden index'' $J$ \cite{youden1950index} and measures how much more often the coding procedure flags a memo that actually contains a code than one that does not. $0 < J \le 1$, with $J = 1$ being a perfect classifier. 

Assume that the coding procedure was applied to memos from each lab condition, SALT and PEPPER.  Quantities corresponding to each lab written with superscripts $\mathrm{P}$ for PEPPER and $\mathrm{S}$ for SALT. Under non-differential misclassification, $P_1$ and $P_2$ take the same values for both SALT and PEPPER:

\begin{equation}
\arm{\Et}{P} = \frac{\arm{\Em}{P} - P_2}{P_1 - P_2},
\qquad
\arm{\Et}{S} = \frac{\arm{\Em}{S} - P_2}{P_1 - P_2} .
\end{equation}

This assumes that M.V. coded both kinds of memos similarly. There are several reasons to believe this is a reasonable assumption. Memos were selected and coded randomly, and excerpts often did not contain explicit information about which lab section a student was in. The length and structure of memos in SALT and PEPPER were similar also similar, making differential coding across the lab types less likely. 

The difference $\arm{\Et}{P}-\arm{\Et}{S}$ is the gap in true prevalence between PEPPER and SALT. Subtracting, the $P_2$ terms in the numerators cancel:

\begin{equation}
\Delta \Et
\;=\arm{\Et}{P} - \arm{\Et}{S}
\;=\; \frac{\arm{\Em}{P} - \arm{\Em}{S}}{P_1 - P_2}
\;=\; \frac{\Delta \Em}{J}.
\label{eq:gap}
\end{equation}

Hence, the correction to the \emph{gap} between the measured $\arm{\Em}{P}$ and $\arm{\Em}{S}$ requires only $J$ and is invariant to whether M.V. systematically over or under coded. For example, $(P_1,P_2) = (0.70,\,0.00)$ and $(1.00,\,0.30)$ both give $J = 0.70$ and identical corrections. This is a property of the difference alone. Furthermore, since $J \le 1$, this gap is a \textit{lower bound} on the difference:

\begin{equation}
|\Delta \Et| \;=\; \frac{|\Delta \Em|}{J} \;\ge\; |\Delta \Em|.
\end{equation}

The direction of the displacement is therefore known even though its magnitude is not. Critically, this implies that under the non-differential misclassification assumption, coding error cannot have manufactured a measured gap. A nonzero measured difference means that the true difference at least as large.

\section{Code occurrence by major}\label{sec:major_occurrence}
In semester 1, roughly 1/3 of the students were in a PEPPER condition lab and 2/3 were in a SALT condition lab. In semester 2, the proportion of students in a PEPPER condition lab increased to nearly 1/2. Demographic data were self-reported in these two semesters through a presemester survey and a postsemester survey. We had a response rate of 64\% across both semesters. Table \ref{tab:major} shows student responses for self-reported major. The majority of students were engineering majors; 11\% ($N=100$) were physics, astronomy, or engineering physics majors. Data on student major was not collected in semester 3.

\begin{figure*}
    \centering
    \includegraphics[width=1\linewidth]{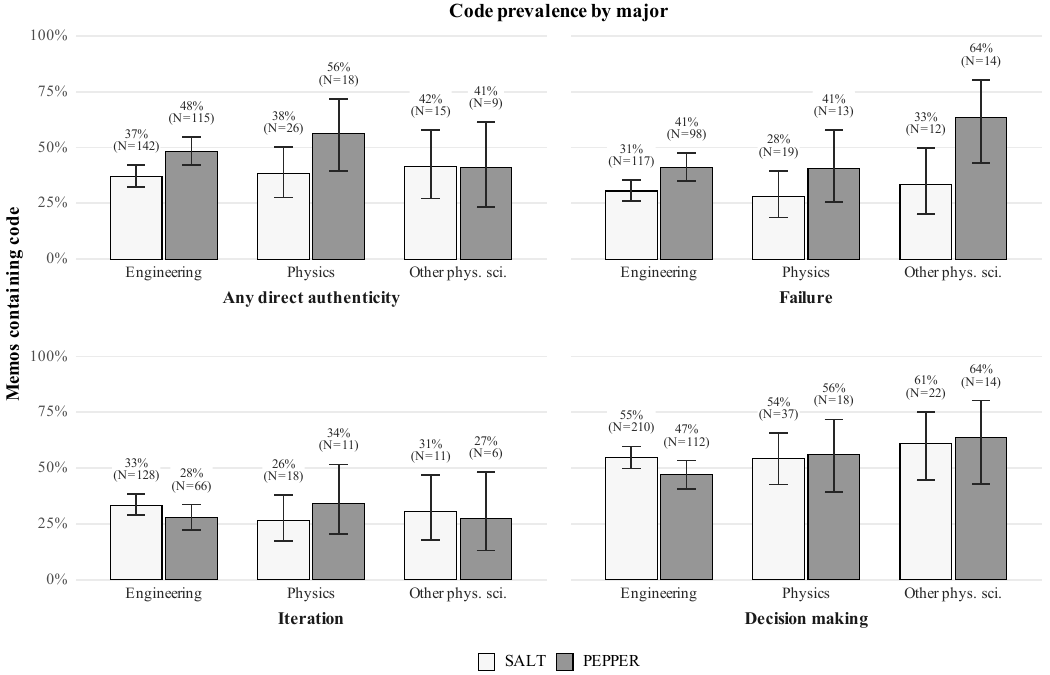}
    \caption{Breakdown of codes by major across SALT and PEPPER.}
    \label{fig:majorcodes}
\end{figure*}

Prevalence of direct authenticity, failure, iteration, and decision-making codes are reported in Figure \ref{fig:majorcodes} split by major. Students who reported their major as ``Life science or biology'' or ``Other'' are omitted due to small $N$ across the semesters. We do not observe any clear trends in how majors in the respective conditions reported each code.

\begin{table}[t]
\centering
\caption{Respondent major, Fall 2025 and Spring 2025 combined.}
\label{tab:major}
\begin{tabularx}{\columnwidth}{@{}X r@{}}
\toprule
Major & Semesters 1 \& 2 ($N = 899$) \\
\midrule
Engineering                      & 621 (69.1\%) \\
Physics/astronomy/eng physics    & 100 (11.1\%) \\
Other physical science           & 58 (6.5\%) \\
Life science or biology          & 14 (1.6\%) \\
Other                            & 9 (1.0\%) \\
Did not disclose                 & 86 (9.6\%) \\
No answer                        & 11 (1.2\%) \\
\bottomrule
\end{tabularx}
\end{table}

\bibliography{apssamp.bib, references.bib}

\end{document}